%% file: main.tex
\documentclass[11pt,a4paper,reqno]{amsart}

\usepackage[T1]{fontenc}
\usepackage[british]{babel}
\usepackage{mathtools}
\usepackage{libertinus}
\usepackage{libertinust1math}
\usepackage[hcentering,width=151mm,top=28mm,bottom=29mm,headheight=14pt,headsep=7mm]{geometry}
\usepackage{microtype}
\usepackage{booktabs,algorithm,algpseudocode,needspace}
\usepackage{xcolor}
\definecolor{linkink}{HTML}{1B425D}
\usepackage[colorlinks,allcolors=linkink,bookmarksnumbered]{hyperref}
\usepackage{bookmark}
\hypersetup{
  pdftitle={Learning intersections of two halfspaces},
  pdfauthor={Shunqi Lu},
  pdfsubject={Data Structures and Algorithms (cs.DS)},
  pdfkeywords={randomised algorithms, PAC learning, intersections of halfspaces,
               Forster decomposition, boosting},
  pdfdisplaydoctitle=true
}

\makeatletter
\renewcommand{\@settitle}{%
  \begingroup\centering
    \fontsize{20}{23}\selectfont\bfseries\@title\par
  \endgroup}
\renewcommand{\@setauthors}{%
  \begingroup\centering\vskip 11pt
    \large\scshape\textls[70]{\authors}\par
  \endgroup}
\renewcommand{\@setdate}{\@date\@addpunct.}
\renewcommand{\section}{\@startsection{section}{1}{\z@}%
  {-1.1\linespacing \@plus .4\linespacing}{.55\linespacing}%
  {\normalfont\large\scshape\centering}}
\renewcommand{\subsection}{\@startsection{subsection}{2}{\z@}%
  {-.82\linespacing \@plus .3\linespacing}{-.55em}%
  {\normalfont\bfseries}}
\renewcommand{\fnum@algorithm}{\fname@algorithm~\thealgorithm.}
\renewcommand{\@biblabel}[1]{[#1]}
\makeatother

\algrenewcommand{\alglinenumber}[1]{\footnotesize #1}
\algrenewcommand{\algorithmicindent}{1.25em}
\newtheorem{theorem}{Theorem}
\newtheorem{lemma}[theorem]{Lemma}
\newtheorem{proposition}[theorem]{Proposition}

\newcommand{\R}{\mathbb R}
\newcommand{\E}{\mathbb E}
\newcommand{\ind}{\mathbf{1}}
\newcommand{\eps}{\varepsilon}
\newcommand{\norm}[1]{\left\lVert #1\right\rVert}
\newcommand{\abs}[1]{\left\lvert #1\right\rvert}
\DeclareMathOperator{\poly}{poly}
\DeclareMathOperator{\err}{err}
\DeclareMathOperator{\sgn}{sign}

\title{Learning intersections of two halfspaces}
\author{Shunqi Lu}
\date{12 December 2026}

\begin{document}

\begin{abstract}
We give a randomised improper PAC learner for the
intersection of two closed affine halfspaces under an arbitrary
distribution on points with rational coordinates. Let $d$ denote the
dimension after homogenisation. For fixed accuracy, confidence and
coordinate bit length, the algorithm takes $2^{O(A+d/A)}$ bit operations
and uses $2^{O(A)}$ labelled examples, where $\log(2d)\le A\le\sqrt d$.
The storage requirement and the time to classify a new point are both
$2^{O(A)}$. Thus one may learn in time $2^{O(\sqrt d)}$, or in time
$2^{O(d/\log(2d))}$ with polynomial sample size, storage and query time.
The algorithm uses Gaussian directions to select successive spherical
caps after a change of coordinates determined by the positive examples.
By considering the two defining inequalities in turn, we obtain
separate bounds on the proportion of the sample retained and the
probability of finding suitable caps.
\end{abstract}
\maketitle
\vspace{-\baselineskip}

\section{Introduction}\label{sec:introduction}

Consider a sample labelled by the intersection of two halfspaces.
Every positive point satisfies both defining inequalities. For a
negative point one knows only that at least one fails. Suppose that
in some region the first inequality fails on at most a fraction $p$
of the points. The second inequality, taken alone, then has error at
most $p$ there. We shall see how to find such regions and how the
time required depends on the number of labelled examples available.

Let $x=(x_{\mathrm{raw}},1)$, where $x_{\mathrm{raw}}\in\mathbb Q^{d-1}$
and each coordinate has an encoding of at most $B$ bits. For two unknown
vectors $w_1,w_2\in\R^d$, the label $y\in\{-1,+1\}$ is given by
\[
  y=+1 \quad\Longleftrightarrow\quad
  w_1^\top x\ge0 \quad\text{and}\quad w_2^\top x\ge0.
\]
The coefficients of both inequalities may be arbitrary real numbers.
We work in Valiant's realisable PAC model~\cite{Valiant84}. The algorithm
receives independent examples $(x,y)$ from a common distribution and
observes only the label of the intersection. We write $\log$ for the
natural logarithm.

\begin{theorem}\label{thm:main}
Let $\log(2d)\le A\le\sqrt d$ and $0<\eps,\delta<1$. There is a
randomised improper learning algorithm which, with probability at least
$1-\delta$, returns a classifier of error at most $\eps$ under the
input distribution. Its resource bounds are
\[
\begin{aligned}
 \textnormal{training time} &\le 2^{O(A+d/A)}\poly(B,1/\eps,\log(2/\delta)),\\
 \textnormal{labelled examples} &\le
    \frac{2^{O(A)}\log^2(2/\eps)+O(\log(2/\delta))}{\eps},\\
 \textnormal{storage and query time} &\le 2^{O(A)}\poly(B,1/\eps,\log(2/\delta)).
\end{aligned}
\]
Time is measured in bit operations. Storage is the number of bits in the
classifier, and query time is the time taken to classify one further
point subject to the same bound $B$.
\end{theorem}

The algorithm returns a majority vote. Each voter classifies a point
by a sequence of linear and quadratic tests. The vote need not itself
be an intersection of two halfspaces. To answer a query it suffices
to evaluate the selected rules, however many others were tried during
training.

\begin{table}[t]
\centering
\caption{Distribution-free PAC bounds for fixed $B$, $\eps$ and $\delta$.}
\label{tab:tradeoff}
\small
\renewcommand{\arraystretch}{1.28}
\begin{tabular*}{\linewidth}{@{\extracolsep{\fill}}lcc@{}}
\toprule
Method & Training time & Labelled examples \\
\midrule
Enumeration~\cite[Appendix~B]{APS26}
  & $2^{O(d)}$ & $O(d)$ \\
Alman, Patel and Servedio~\cite[Theorem~10]{APS26}
  & $2^{\sqrt d\,(\log d)^{O(1)}}$ & $2^{\sqrt d\,(\log d)^{O(1)}}$ \\
\midrule
This paper, $A=\sqrt d$
  & $2^{O(\sqrt d)}$ & $2^{O(\sqrt d)}$ \\
This paper, $A=\log(2d)$
  & $2^{O(d/\log(2d))}$ & $\poly(d)$ \\
\bottomrule
\end{tabular*}
\par\smallskip
{\footnotesize In the last two rows the sample bound holds also for storage
and for the time per query.\par}
\end{table}

\Needspace{6\baselineskip}
Table~\ref{tab:tradeoff} compares the two extremes with earlier bounds.
The choice $A=\sqrt d$ minimises $A+d/A$ and dispenses with the
logarithmic factors in both exponents. At $A=\log(2d)$, polynomially
many examples suffice and training still takes subexponential time.
In the few dimensions where the interval is empty, both bounds follow
by taking
$a=\max\{2,\lceil\log(2d)\rceil\}$ in Section~\ref{sec:strategy}.

\subsection{Background}
On $m\ge d$ points two halfspaces induce at most $(em/d)^{2d}$ pairs
of labellings by Sauer's lemma~\cite{Sauer72}. Their intersections
therefore have VC dimension $O(d)$. For fixed $\eps$ and $\delta$,
$O(d)$ examples suffice for a consistent learner in this
class~\cite{VC71}. To obtain the first row of Table~\ref{tab:tradeoff},
try all $2^{O(d)}$ assignments of the negatives to the two linear
forms. For each assignment solve two linear programmes. Require each
form to be non-negative on all positives and at most $-1$ on the
negatives assigned to it. The latter condition entails no loss,
since on a finite sample we may rescale each form separately.

The choice of representation matters for the running time. Unless
$\mathrm{NP}=\mathrm{RP}$, Khot and Saket~\cite{KS11} rule out
polynomial-time learning with a fixed positive advantage if the
hypothesis must be a function of a fixed number of halfspaces.
Sherstov~\cite{Sherstov13} exhibited intersections on the Boolean cube
for which any polynomial whose sign represents the intersection exactly
has degree $\Omega(d)$. In our construction both the number of voters and the
number of tests per voter may grow with the dimension.

Alman, Patel and Servedio~\cite[Theorem~18]{APS26} learn Boolean
functions of $k$ halfspaces with a factor $2^{\sqrt d\,(\log d)^{O(k)}}$
in both time and sample size. They state the running time in the
second row of Table~\ref{tab:tradeoff} for real inputs, without a
separate bit bound. After a Forster decomposition they seek a Gaussian
cut for which nearly all the retained points lie on one side of a
defining hyperplane. On a sequence of $2^{\Omega(\sqrt d\log d)}$
labelled examples their weak learner~\cite[Algorithm~1 and Lemma~16]{APS26}
attains advantage $2^{-O(\sqrt d\log d)}$ with probability at least $19/20$.

Here we apply the approximate Forster decomposition of Diakonikolas,
Tzamos and Kane~\cite{DTK23} to the positive examples alone. We
alternate the two inequalities in the analysis of successive cuts.
The resulting weak learner works on every non-empty finite realisable
sample. Repetition on the same sample increases the probability of
obtaining the prescribed advantage. We use the numbering of the full
versions of~\cite{APS26} and~\cite{DTK23}.

\section{Outline}\label{sec:strategy}

Fix a non-empty multiset $S$ of $m$ examples consistent with the target.
For a probability measure $\nu$ on its occurrences define the
\emph{advantage} of a rule $g$ to be $\Pr_\nu(g(x)=y)-1/2$. Unless
otherwise specified, each occurrence has mass $1/m$. A rule of
advantage $e$ on a region of mass $\alpha$ has advantage at least
$\alpha e$ on $S$ if we assign the majority label of the complement
to all points outside the region.

We call one run of Algorithm~\ref{alg:path} a \emph{path}. It visits a sequence of
nested regions and returns a single rule. The only information about
$A$ required by the algorithm is the integer $a=\max\{2,\lceil A\rceil\}$.

\Needspace{7\baselineskip}
\begin{proposition}\label{prop:search}
Let $a$ be an integer with $\max\{2,\log(2d)\}\le a\le2\sqrt d$.
On every such multiset $S$, one path takes $\poly(m,d,B)$ bit
operations. There are absolute positive integers $C,C'$ such that,
with probability at least $\exp(-C'(a+d/a))$, the rule returned
has advantage at least $4\gamma$, where $\gamma=2^{-Ca}$. The best
rule on $S$ from $\exp(O(a+d/a))$ independent paths attains this
advantage with probability at least $3/4$.
\end{proposition}

The advantage determines how many rules suffice for the final vote.
The probability of success determines how many paths we try to find
one such rule. All trials use the same labelled examples.

\subsection{Regions}
Suppose, as in the introduction, that the first inequality fails on a
fraction at most $p$ of the present region. The second inequality alone
would give error at most $p$. Its coefficients, however, are unknown,
and we begin with the trivial bound $p=1$.

We use the positives to choose a subspace and a change of coordinates.
We then project the points in the subspace radially onto the unit
sphere in $\R^r$. Write $s$ for the scalar product of such a point
with the unknown unit normal
of the second halfspace. The mean of $s^2$ over the positives is at
least $1/(2r)$. We compare the class means and the two matrices of
second moments. A sufficiently large discrepancy gives a useful
threshold rule at once. Otherwise, Lemma~\ref{lem:moments} bounds the
fraction of positives with $s\ge1/(4\sqrt r)$, although these points
account for a fixed proportion of the guaranteed second moment.
As this fraction decreases, the lower bound on their root mean
square projection increases.

A suitably chosen spherical cap favours points with large positive
projection. Within this cap the second inequality seldom fails, and
we may repeat the argument with the roles of the inequalities reversed.
Neither normal is known to the algorithm. It tries random caps and
judges the resulting rules by their agreement with the observed labels.

\subsection{Paths}
A cap has the form $G^\top u\ge T$, where $u$ is a unit vector and $G$
is a standard Gaussian vector. If the component of $G$ along the
unknown normal is sufficiently large, a point of positive score $s$ is
more likely to be retained. We measure this gain by a factor $\exp(bs)$
subject to an upper cut-off. Lemma~\ref{lem:cap} gives a lower bound of
$\exp(-O(T^2))$ on the fraction retained by a successful cut and of
$\exp(-O(T^2+b^2/T^2))$ on the probability of such a cut.

For a single cut with $b$ of order $\sqrt d$, taking $T^2$ of order
$a$ gives the two exponents in Proposition~\ref{prop:search}. Repeating
this choice at each step would multiply both exponents by the length
of the path. In Section~\ref{sec:alternation} we vary the thresholds
so that the sums of $T^2$ and $b^2/T^2$ along the entire path are
$O(a)$ and $O(d/a)$, respectively. These are the estimates
\eqref{eq:retention} and~\eqref{eq:alignment}.

Section~\ref{sec:arithmetic} accounts for the bit operations on a path.
In Section~\ref{sec:generalization} we use boosting~\cite{Schapire90}
to form a vote, and bound the number of labellings induced by all
possible votes. The number of unsuccessful trials does not enter this
count.

\input{proof}

\section{Question}\label{sec:outlook}

At $A=\log(2d)$, Proposition~\ref{prop:search} guarantees a rule of
advantage $d^{-O(1)}$ on every non-empty realisable multiset. Given
the subspaces, maps and cap directions in the representation of
Section~\ref{sec:arithmetic}, one can check the advantage of a path in
time polynomial in $m$, $d$ and $B$. Finding a suitable path accounts
for the superpolynomial term in our time bound. Can the concentration
of the second moment in~\eqref{eq:high} be used to find such a path
in polynomial time from the labelled examples alone?

\bibliographystyle{abbrv}
\bibliography{references}
\end{document}

%% file: proof.tex
\section{Prediction}\label{sec:regions}

Let $\mu$ be uniform on the occurrences of $S$. Until
Section~\ref{sec:generalization} we keep $S$ fixed. For the purposes of
the proof we may suppose that neither defining linear form vanishes on
$S$. Indeed, increase each intercept by a positive number smaller than
the absolute value of every negative value of the corresponding form
on $S$. If there is no such value, any positive increment will do.
This preserves both halfspace decisions on $S$. We make no assumption
about the mass of either boundary under the original distribution.

At any stage the current region $R$ lies in a linear subspace $W$ of
dimension $D$. Initially $R=W=\R^d$. Call a region of positive mass
\emph{balanced} if its proportion of positive examples lies in
$[1/3,2/3]$. On an unbalanced region the majority rule has advantage
at least $1/6$. As in Section~\ref{sec:strategy}, we extend every local
rule by the majority label on the complement, choosing $+1$ in a tie
or on an empty complement.

\subsection{Normalisation}
Suppose that $R$ is balanced. Apply the Forster decomposition
\cite[Proposition~7.1]{DTK23} with tolerance $1/2$ to the multiset of
\emph{positive} points in $R$. With probability bounded below by an
absolute positive constant we obtain a subspace $V\subseteq W$, of
dimension $r\ge1$, containing at least a fraction $r/D$ of these
points, together with a linear isomorphism $F:V\to\R^r$. We may apply
the decomposition in the span of the positives, since its dimension
is at most $D$.

Put $L=R\cap V$ and $\nu=\mu(\,\cdot\mid L)$. Following
\cite[Section~2.3]{APS26}, normalise the transformed points radially.
Write
\[
 u(x)=\frac{Fx}{\norm{Fx}},\qquad
 P=\nu(\,\cdot\mid y=+1),\qquad N=\nu(\,\cdot\mid y=-1).
\]
We use $N$ only when $L$ is balanced. Since at least a third of the
points in $R$ are positive, the decomposition gives
\begin{equation}\label{eq:restriction}
 \mu(L\mid R)\ge \frac{r}{3D},
 \qquad
 \frac{I_r}{2r}\preceq M_P:=\E_P[uu^\top]\preceq\frac{3I_r}{2r}.
\end{equation}
If $L$ is unbalanced, we may again return its majority rule.

Suppose that one of the two inequalities fails on a fraction at most
$p$ of $R$. Call this the first inequality for the time being.
Express the second linear form in the new coordinates by composing
it with $F^{-1}$. The resulting form is non-zero, since it takes
a strictly positive value at each point of $L$ labelled $+1$. Let
$w$ be its unit normal and put $s=w^\top u$. If $L$ is balanced, then
\begin{equation}\label{eq:companion}
 s>0\ \text{on }P,\qquad \E_P s^2\ge\frac{1}{2r},
 \qquad c:=N(s>0)\le\frac{9pD}{r}.
\end{equation}
The middle assertion follows from~\eqref{eq:restriction}. For the
last, the negatives in $L$ have mass at least $r/(9D)$ relative to
$R$, and every one of them with $s>0$ violates the first inequality.

\subsection{Moments}
For $U=P,N$ put $m_U=\E_U u$ and $M_U=\E_U[uu^\top]$. Fix
\[
 \tau=2^{-16}d^{-2},\qquad \eta=\frac{\tau^2}{1024d}.
\]
On a balanced $L$ the algorithm tests all thresholds of the two scores
\begin{equation}\label{eq:scores}
 \widehat v^\top u,\qquad u^\top(M_N-M_P)u,\qquad
 \norm{\widehat v-(m_P-m_N)}\le\frac{\tau}{16d}.
\end{equation}
For each threshold the algorithm tests both assignments of opposite
labels to the upper level set and its complement in $L$. It also tests
the two constant rules. These tests require neither $w$ nor $p$.

\begin{lemma}\label{lem:moments}
Suppose that \eqref{eq:restriction} and \eqref{eq:companion} hold
and that $\tau\le p\le1$. Either one of the rules just described has
advantage at least $\eta$ on $L$, or, with $Y=\sqrt r\,s$,
\begin{equation}\label{eq:high}
 h:=P(Y\ge1/4)\le H:=\min\{1,24\sqrt{pD/r}\},
 \qquad
 \E_P[Y^2\ind_{\{Y\ge1/4\}}]\ge\frac{7}{16}.
\end{equation}
For $p=\tau$ the first alternative always holds.
\end{lemma}

\begin{proof}
Give the two classes equal weight for the moment. Suppose a score
takes values in $[-3,3]$ and its class means differ by $g$ in absolute
value. Assign the upper level set to the class with the larger mean.
A point of score $z$ lies in this set with probability $(z+3)/6$
if the threshold is uniform on $[-3,3]$. The mean advantage is
therefore $g/12$, and some threshold does at least as well.

If the true proportion of positives in $L$ is $1/2+\xi$, restoring
the class weights alters this advantage by at most $\abs{\xi}$.
The better constant has advantage $\abs{\xi}$. Hence we obtain
advantage at least $\max\{g/12-\abs{\xi},\abs{\xi}\}\ge g/24$.

Both scores in~\eqref{eq:scores} lie in $[-3,3]$. Write $v=m_P-m_N$.
If $\norm v\ge\tau/(4\sqrt r)$, the difference of the means of the
first score satisfies
\[
 \widehat v^\top v\ge\norm v^2/2\ge\tau^2/(32r).
\]
For the second score, the mean under $N$ less the mean under $P$
equals $\operatorname{tr}((M_N-M_P)^2)=\norm{M_N-M_P}_{\mathrm F}^2$.
If no rule attains advantage $\eta$, both gaps are less than
$24\eta$. Thus, using~\eqref{eq:restriction} for the last inequality,
\[
 \norm v\le\frac{\tau}{4\sqrt r},\qquad
 \norm{M_N-M_P}_{\mathrm F}\le\sqrt{24\eta}\le\frac1r,\qquad
 M_N\preceq\frac3r I_r .
\]

Since $s$ is positive on $P$, the Cauchy--Schwarz inequality on the
set $\{s>0\}$ under $N$ gives
\[
 \frac{h}{4\sqrt r}\le\E_P s
 \le \E_N s+\frac{\tau}{4\sqrt r}
 \le \sqrt{c\,\E_N s^2}+\frac{\tau}{4\sqrt r}
 \le \sqrt{3c/r}+\frac{\tau}{4\sqrt r}.
\]
Now \eqref{eq:companion} and $\tau\le p$ give $h\le H$. The contribution
from $Y<1/4$ to $\E_P Y^2$ is at most $1/16$, whereas
$\E_P Y^2\ge1/2$. This proves~\eqref{eq:high}. Since $Y^2\le r$, it
also gives $h\ge7/(16r)$. For $p=\tau$ this is impossible, as
$H\le24/(256\sqrt{dr})\le3/(32r)$.
\end{proof}

Since $r\le D\le d$ and $p\le1$, the definition of $H$ gives
\begin{equation}\label{eq:H}
 H\ge\sqrt p,\qquad rH\le 24\sqrt{pDr}\le24d\sqrt p .
\end{equation}
The second bound will allow us to reduce the cost of the next cut as
$p$ decreases, even when the dimension changes.

\section{Caps}\label{sec:caps}

Suppose that $L$ is balanced and let $s$ be as in~\eqref{eq:companion}. For
$T\ge1$ draw a standard Gaussian vector $G$ in $\R^r$ and take the cap
\[
 C_G=\{x\in L:G^\top u(x)\ge T\}.
\]
Each point belongs to $C_G$ with the same probability
$q_T=\Pr(Z\ge T)$, where $Z$ is a standard normal variable. Put
\[
 M_T=(2q_T)^{-1},\qquad
 D_T(b)=\E_P\min\{\exp(bs),M_T\}\quad(b>0).
\]
We shall use $D_T(b)$ to estimate the gain in the probability of
retaining a positive point when $G$ has a sufficiently large component
along $w$. The algorithm samples $G$ without imposing this condition.

\begin{lemma}\label{lem:cap}
Let $0<\rho\le1$ and $z=\max\{2T,4b/T\}$. If $D_T(b)\ge 12/\rho$,
then, with probability at least $q_T\exp(-3z^2)$,
\begin{equation}\label{eq:cap}
 \nu(C_G)\ge q_T,\qquad \nu(s\le0\mid C_G)\le\rho .
\end{equation}
In particular, $\log(1/q_T)=O(T^2)$ and the logarithm of the
reciprocal of the success probability is $O(T^2+b^2/T^2)$.
\end{lemma}

\begin{proof}
Write $q(t)=\Pr(Z\ge t)$. For $0\le t\le T$, translating the integral
for $q(T)$ to the left by $T-t$ gives
\begin{equation}\label{eq:tailratio}
 q(t)\ge q(T)\exp((T^2-t^2)/2).
\end{equation}
Indeed, the ratio of the translated density to the original density
is least at the lower limit. Taking $t=0$ gives $M_T\ge\exp(T^2/2)$.
Integration over $[T,T+1]$ gives $q_T\ge\exp(-3T^2)$ for $T\ge1$.

By the same estimate, $G^\top w\in[z,z+1]$ with probability at least $\exp(-3z^2)$. Conditional on $G^\top w=z'$ in
this interval, the projection $G^\top u$ has the distribution of
\[
 z's+\sqrt{1-s^2}\,Z.
\]
A point with $s\le0$ is therefore retained with probability at most
$q_T$. We claim that for $s\ge0$ the probability is at least
$q_T\min\{\exp(bs),M_T\}$. If $z's\ge T$, it is at least $1/2=q_TM_T$.
Otherwise $0\le s<1/2$, since $z'\ge2T$. Using
$(1-s^2)^{-1/2}\le1+s^2$ we obtain
\[
 \frac{T-z's}{\sqrt{1-s^2}}\le T-z's+Ts^2\le T-z's/2.
\]
By~\eqref{eq:tailratio} the tail probability at the last argument is
at least $q_T\exp(Tz's/4)\ge q_T\exp(bs)$. This proves the claim,
including the cases $s=\pm1$ in which the projection is constant.

Under the same conditioning, consider
\[
 X=\nu(C_G)-\frac{\nu(C_G\cap\{s\le0\})}{\rho}.
\]
At least a third of the mass of $L$ is positive. The preceding bounds
thus give $\E X\ge q_T(D_T(b)/3-1/\rho)\ge2q_T$. Since $X\le1$,
we have $\E X\le q_T+\Pr(X\ge q_T)$. Hence $X\ge q_T$ with
conditional probability at least $q_T$, and this event implies both
inequalities in~\eqref{eq:cap}. Integrating over $z'\in[z,z+1]$
proves the lemma.
\end{proof}

\subsection{Gain}
Suppose that a set $E$ of positive examples has $P$-mass $v$ with
$0<v\le H$, that $\E_P[Y^2\ind_E]\ge1/4$ and that $\exp(bs)\le M_T$
on $E$. We claim that if $\lambda=b/(2\sqrt{rH})\ge2$, then
\begin{equation}\label{eq:jensen}
 D_T(b)\ge v\cosh\!\left(\frac{b}{2\sqrt{rv}}\right)
 \ge\frac{v}{2}\exp\!\left(\lambda\sqrt{H/v}\right)
 \ge\frac{H}{2}\exp(\lambda).
\end{equation}
Indeed, $\exp(bs)\ge\cosh(bs)$ on $E$, and the function
$t\mapsto\cosh(b\sqrt t)$ is convex on $[0,\infty)$ by its power
series. Apply Jensen's inequality to $s^2$ under $P$ conditional
on $E$, observing that $\E_P[s^2\mid E]\ge1/(4rv)$. The last
inequality follows on putting $x=\sqrt{H/v}\ge1$ and using
$2\log x\le\lambda(x-1)$.

\section{Search}\label{sec:alternation}

Let $J=\lceil\log_2 a\rceil$. We associate with each state
$j\in\{0,\ldots,J+2\}$ a bound $p_j$ on the fraction of points in
the current region violating one of the defining inequalities. Put
\begin{equation}\label{eq:states}
 p_j=2^{-j}\quad(0\le j<J),\qquad
 p_J=a^{-1},\qquad p_{J+1}=a^{-4},\qquad p_{J+2}=\tau.
\end{equation}
The bounds decrease, since $2^{J-1}<a$ and $a^4\le16d^2$.

We call an initial segment of a path \emph{successful} if each
subspace restriction satisfies~\eqref{eq:restriction}, each cut of
threshold $T$ retains at least a fraction $q_T$ of $L$, and in each
state $j$ visited so far some inequality fails on at most a fraction
$p_j$ of the current region. The initial state satisfies this last
condition trivially. To pass to a new state we shall establish the
new bound for the \emph{other} inequality. By Lemma~\ref{lem:moments}, a
successful path must yield a prediction at the latest in state $J+2$.

\subsection{Thresholds}
From a state $j<J$ we may advance one step or go straight to $J$.
For the direct move and for the two steps following $J$ we use the
same threshold $T_\star$. Set
\begin{equation}\label{eq:large}
 T_\star=\lceil 8\sqrt a\rceil,\qquad b_\star=256\sqrt d,\qquad
 M_\star=M_{T_\star}\ge e^{32a}\ge(2d)^{32}.
\end{equation}
In particular, $M_\star\ge96d/\tau$ and $M_\star\ge100da$. For an
ordinary step from $j$ to $j+1$ with $j<J$, take
\begin{equation}\label{eq:ordinary}
 \ell=16\lceil\log_2(2a)\rceil,\qquad
 T_j=\left\lceil\sqrt{32(j+1)(\ell+a\,2^{-\lfloor j/4\rfloor})}\right\rceil .
\end{equation}
We shall prove that at least one of the two choices suffices at each
$j<J$. Algorithm~\ref{alg:path} chooses between them by tossing a
fair coin. It need never evaluate $D_T(b)$ or decide whether a path
has so far been successful.

Every rule returned on $R$ or $L$ is extended by the majority label
on its complement in $S$. In particular, a query outside the chosen
region can be answered as soon as it fails a membership test.

\subsection{Termination}
Suppose that we have reached $j=J$ or $j=J+1$ along a successful
path. Put $p=p_j$. Assume that the subspace restriction succeeds and
that none of the local rules attains advantage $\eta$. It suffices to
prove $D_{T_\star}(b_\star)\ge12/p_{j+1}$, for then
Lemma~\ref{lem:cap} applies with $\rho=p_{j+1}$.

By Lemma~\ref{lem:moments}, the points with $Y\ge1/4$ contribute at
least $7/16$ to $\E_P Y^2$. Consider the subset on which
$\exp(b_\star s)\ge M_\star$. If their contribution is at least $1/8$,
their $P$-mass is at least $1/(8r)$, since $Y^2\le r$. In this case
\[
 D_{T_\star}(b_\star)\ge M_\star/(8r)\ge12/\tau.
\]
Otherwise the remaining points with $Y\ge1/4$ contribute at least
$1/4$ and have mass at most $H$. By~\eqref{eq:H},
$b_\star/(2\sqrt{rH})\ge26p^{-1/4}$. Using~\eqref{eq:jensen} and the inequality
$e^{10t}\ge24t^2$ for $t\ge1$, we obtain
\begin{equation}\label{eq:finish}
 D_{T_\star}(b_\star)\ge
 \tfrac12\sqrt p\,\exp(26p^{-1/4})\ge12\exp(16p^{-1/4}).
\end{equation}

For $p=a^{-1}$ we have $16a^{1/4}\ge4\log a$. For $p=a^{-4}$ we have
$16a\ge\log(1/\tau)$, since $a\ge\log(2d)$. Thus in either case we
obtain the required bound. A cut satisfying~\eqref{eq:cap} retains a
fraction at least $q_{T_\star}$ of $L$ and gives the required control
of the second inequality in state $j+1$.

\begin{algorithm}[H]
\caption{Search}\label{alg:path}
\begin{algorithmic}[1]
\Require A non-empty labelled multiset $S$ and an integer $a$ as in Proposition~\ref{prop:search}.
\Ensure A rule on the original input space.
\State $R\gets\R^d$, $W\gets\R^d$, $j\gets0$
\While{$\mu(R)>0$}
  \State \textbf{if} $R$ is unbalanced \textbf{then} \Return the majority on $R$
  \State Compute $(V,F)$ on the positive points of $R$ in $W$
  \State \textbf{if} the decomposition fails the checks of Section~\ref{sec:arithmetic} \textbf{then} \Return the majority of $S$
  \State $L\gets R\cap V$
  \State \textbf{if} $L$ is unbalanced \textbf{then} \Return the majority on $L$
  \State Set $u(x)\gets Fx/\norm{Fx}$ for $x\in L$
  \State Choose the best rule $g$ on $L$ among the constants and the thresholds in~\eqref{eq:scores}
  \State \textbf{if} $g$ has advantage at least $\eta$ on $L$ \textbf{then} \Return $g$ on $L$
  \State \textbf{if} $j=J+2$ \textbf{then} \textbf{break}
  \If{$j\ge J$}
    \State $(T,k)\gets(T_\star,j+1)$
  \Else
    \State Choose $(T,k)$ uniformly from $(T_\star,J)$ and $(T_j,j+1)$
  \EndIf
  \State Draw $G$ in $\R^{\dim V}$ by the Gaussian sampling procedure of Section~\ref{sec:arithmetic}
  \State $R\gets\{x\in L:G^\top u(x)\ge T\}$, $W\gets V$, $j\gets k$
\EndWhile
\State \Return the majority of $S$
\end{algorithmic}
\end{algorithm}

\subsection{Progress}
Now let $j<J$, under the same assumptions on the path and the local
rules. If $D_{T_\star}(b_\star)\ge12a$, Lemma~\ref{lem:cap} permits
a direct move to $J$. Suppose, therefore, that this bound fails.
Since $b_\star\ge\sqrt r$ and $s>0$ on $P$,
\[
 \E_P\min\{e^Y,M_\star\}<12a.
\]
For $Y>\ell$ we have
\[
 \frac{Y^2}{\min\{e^Y,M_\star\}}
 \le\max\{e^{-\ell/2},d/M_\star\}\le\frac1{100a}.
\]
Indeed, $Y^2\le e^{Y/2}$ for $Y\ge\ell\ge32$, and $Y^2\le r$.
It follows that the contribution from $Y>\ell$ to $\E_P Y^2$ is
less than $12/100<1/8$. By~\eqref{eq:high}, the set
$E=\{1/4\le Y\le\ell\}$ has mass at most $H$ and contributes at
least $1/4$.

For the ordinary step put $b_j=16(j+1)\sqrt{rH}$. On $E$ we have
\[
 b_j s\le16(j+1)\ell\le T_j^2/2\le\log M_{T_j}.
\]
Thus~\eqref{eq:jensen} applies with $\lambda=8(j+1)$. Since
$H\ge\sqrt{p_j}\ge2^{-j}$, it gives
\[
 D_{T_j}(b_j)\ge\tfrac12 H e^{8(j+1)}
 \ge 2^{-j-1}e^{8(j+1)}\ge12\cdot2^{j+1}\ge12/p_{j+1}.
\]
For the last step we used $p_J\ge2^{-J}$. Lemma~\ref{lem:cap}
now applies to the ordinary move. Consequently the coin in
Algorithm~\ref{alg:path} selects a sufficient threshold with
probability at least $1/2$ at every such state.

\subsection{Cost}
It remains to sum the costs over the states visited by the path.

\begin{proof}[Proof of Proposition~\ref{prop:search}]
We first use exact Gaussian draws. A path makes at most $J+3$
subspace restrictions. Since the dimension $r$ at one restriction
is the ambient dimension $D$ at the next, the factors $r/D$ telescope.
The product of the fractions $r/(3D)$ in~\eqref{eq:restriction} is
therefore at least $3^{-(J+3)}/d$, including a possible final
restriction before prediction.

For the ordinary steps the two sums to be estimated are
\begin{align}
 \sum_{j<J}T_j^2
 &\le O\!\left(\ell J^2+
   a\sum_{j\ge0}(j+1)2^{-j/4}\right)
 =O(a),\label{eq:retention}\\
 \sum_{j<J}\frac{b_j^2}{T_j^2}
 &\le O\!\left(\frac{d}{a}
   \sum_{j\ge0}(j+1)2^{-j/4}\right)
 =O(d/a).\label{eq:alignment}
\end{align}
In these sums we omit steps not taken. For~\eqref{eq:retention} use
$\ell J^2=O(\log^3(2a))=O(a)$. For~\eqref{eq:alignment} use
$rH\le24d\,2^{-j/2}$ from~\eqref{eq:H} and
$T_j^2\ge32a(j+1)2^{-j/4}$. These estimates hold for every choice
of the intervening subspaces. We use $T_\star$ at most three
times, adding $O(a)$ and $O(d/a)$ to the respective sums.

It follows from~\eqref{eq:retention} that the product of the fractions
$q_T$ retained by successful cuts is at least $\exp(-O(a))$. Since
$J+\log(2d)=O(a)$, the same bound holds after allowance for the
subspace restrictions. A local rule of advantage at least $\eta$
therefore gives advantage at least $\exp(-O(a))$ on $S$, as
$\log(1/\eta)=O(\log(2d))$. Choose $C$ sufficiently large to make
$4\gamma$ a lower bound for this advantage.

Conditional on a successful initial segment, the next subspace
restriction succeeds with probability bounded below by an absolute
positive constant. Either a local rule suffices or we choose a
sufficient threshold with probability at least $1/2$. Given this
choice, Lemma~\ref{lem:cap} bounds the probability of a successful
cut below by $\exp(-O(T^2+b^2/T^2))$. By
\eqref{eq:retention} and~\eqref{eq:alignment}, multiplying these
bounds gives a probability of at least $\exp(-O(a+d/a))$ for the
whole path. To justify the multiplication when the states visited
are random, argue backwards from $J+2$, taking at each state the
smaller bound for the possible continuations. Both estimates hold
uniformly over all such continuations.

A further factor of $1/2$ per cut leaves this probability bound
unchanged up to the absolute constant $C'$. Section~\ref{sec:arithmetic}
shows that this allowance suffices for finite precision and proves the
bit bound. Finally, if the probability of success on one path is $u$,
then $k$ independent paths all fail with probability
$(1-u)^k\le e^{-ku}$. This proves the assertion about repetition.
\end{proof}

\section{Arithmetic}\label{sec:arithmetic}

We first bound the bit lengths of the successive changes of coordinates.
We then show how to sample $G$ accurately enough to preserve the
probability bound of Proposition~\ref{prop:search}.

\subsection{Comparisons}
At each step choose a basis for the span of the positive points in
$R$ from the original homogeneous vectors. Select coordinate positions
on which the basis has full rank. Projection onto these coordinates
is an isomorphism on the span. Apply the decomposition to the
corresponding coordinates of the original points, with their
multiplicities. The input bit length per coordinate is thus at most
$B$ at every step. The algorithm of~\cite[Proposition~7.1]{DTK23}
uses polynomially many bits.

Take the inverse image of the resulting subspace under the projection
restricted to the span. This gives $V$. Composing the linear map of
the decomposition with the projection gives $F$. The lower spectral
bound in~\eqref{eq:restriction} implies that the retained positive
points span $V$, so we may again represent $V$ by original vectors.

The dimensions, the rank of $F$, the proportion of positives retained
and both spectral bounds can be checked in rational arithmetic.
If the decomposition fails to return a pair $(V,F)$ passing these
checks, we return the majority of $S$. Put $f=Fx$ and $Q=f^\top f$.
Then $Q>0$ for every input in $V$, since $F$ is injective and the
last coordinate of $x$ is one. Thus
\[
 uu^\top=\frac{ff^\top}{Q},\qquad
 G^\top u\ge T\quad\Longleftrightarrow\quad
 G^\top f\ge0\ \text{ and }\ (G^\top f)^2\ge T^2Q .
\]
Positive semidefiniteness can be checked by symmetric elimination.
The thresholds in~\eqref{eq:large} and~\eqref{eq:ordinary} can be
computed by integer and dyadic comparisons.

The quadratic score in~\eqref{eq:scores} is rational. For the linear
score, approximate each unit vector by rational bisection to within
$\tau/(32d)$ in Euclidean norm. Subtracting the two class means so
obtained gives the required $\widehat v$. Use this rational vector
to order the \emph{exact} scores. A score $l/\sqrt Q$, with $l$
rational, is specified by its sign and the rational number $l^2/Q$.
Among negative scores the order of the squares is reversed. A threshold
can be stored in the same way. Testing all distinct values with an
inclusive inequality, together with the two constants, deals with
ties exactly.

\subsection{Sampling}
Fix the path up to the present cut, including the verified pair
$(V,F)$. For a sufficiently large absolute integer $C_0$ put
\[
 k=C_0\big(a+\lceil d/a\rceil+\lceil\log_2(2md)\rceil\big),
 \qquad \xi=2^{-k}.
\]
We describe a procedure with a fixed time bound whose output in one
coordinate can be coupled to a standard normal variable to within
$\xi$, except with probability $O(k\xi)$.

Choose a power of two $K_0\in[k,2k]$. Divide $[-K_0,K_0]$ into intervals of
length $\xi$ and propose a midpoint $t$ uniformly at random. Since
the number of intervals is a power of two, a uniform binary index
suffices. Accept $t$ with a dyadic probability in $[0,1]$ within
$2\xi$ of $e^{-t^2/2}$. For $0\le x\le K_0^2/2$, the error in the Taylor
polynomial of degree $n$ for $e^{-x}$ at zero is at most
$x^{n+1}/(n+1)!$. A degree of order $K_0^2+k$ therefore suffices.
Rational evaluation, rounding to a multiple of $\xi$ and truncation
to $[0,1]$ take polynomial time. Proposals in $[-1,1]$ alone give
acceptance probability $\Omega(1/K_0)$. Stop after $O(K_0 k)$ attempts,
returning zero if none succeeds. Choose the implied constant so
that the probability of this last event is at most $\xi$.

Extend the acceptance probabilities to a function constant on each
interval and zero outside $[-K_0,K_0]$. Normalising this function gives a
density at total variation distance $O(K_0\xi+e^{-K_0^2/2})$ from the
standard normal density. Indeed, the derivative of $e^{-t^2/2}$ has
absolute value at most one, so the integrated error before normalisation
is of this order. Both normalising integrals are bounded away from
zero. Couple a draw from this density to a standard normal variable
and round the former to the midpoint of its interval. Allowance for
exhaustion of the attempts gives the asserted bound.

Sample the coordinates independently. Except on an event of
probability $O(dk\xi)$, the projection of each unit vector changes
by at most $\sqrt d\,\xi$. Under an exact Gaussian draw each fixed
projection is standard normal. Its density is bounded, so a union
bound over the $m$ examples gives
\[
 \Pr(\text{some point of } S \text{ changes its membership in } C_G)
 \le O\big((dk+m\sqrt d)\xi\big).
\]
This estimate is conditional on the preceding path, before we impose
any condition on $G^\top w$. For a sufficient threshold the probability
of a successful cut with an exact draw is at least
$\exp(-O(a+d/a))$. Choose $C_0$ so that the error above is at most
half this lower bound. Success on $S$ depends only on which points
belong to the cap. This proves the finite precision assertion used
in Proposition~\ref{prop:search}.

\section{Boosting}\label{sec:generalization}

Draw $n$ independent labelled examples once. Proposition~\ref{prop:search}
applies to every multiset, so we can implement the reweighting in
boosting~\cite{Schapire90} by changing the multiplicities of these
examples in each round.

\subsection{Reweighting}
Take $C$ in Proposition~\ref{prop:search} large enough that
$\gamma=2^{-Ca}\le1/4$. Set
\[
 t=\left\lceil\gamma^{-2}\log(2/\eps)\right\rceil,\qquad
 m=\lceil n/\gamma\rceil,\qquad
 K=2^{2C'(a+\lceil d/a\rceil)}\lceil\log_2(2t/\delta)\rceil .
\]
Here $t$ is the number of voters, $m$ the size of each multiset and
$K$ the number of paths tried in one round. We specify $n$ in the
proof of Theorem~\ref{thm:main}. Write $\sgn(0)=+1$.

\begin{algorithm}[H]
\caption{Boosting}\label{alg:vote}
\begin{algorithmic}[1]
\Require The sample $(x_i,y_i)_{i=1}^n$ and the parameters $a,\gamma,t,m,K$.
\Ensure A classifier, or a report of failure.
\State $\pi_i\gets 1/n$ for $1\le i\le n$
\For{$j=1,\ldots,t$}
  \State $F_0\gets0$ and $F_i\gets\sum_{l=1}^i \pi_l$ for $1\le i\le n$
  \State Form $S_j$ with $\lfloor mF_i\rfloor-\lfloor mF_{i-1}\rfloor$ copies of $(x_i,y_i)$ for each $i$
  \State Run Algorithm~\ref{alg:path} independently $K$ times on $(S_j,a)$
  \State Let $g_j$ be a returned rule of greatest accuracy on $S_j$
  \State \textbf{if} $\sum_{i=1}^n \pi_i y_i g_j(x_i)<2\gamma$ \textbf{then} \Return failure
  \State $\pi_i\gets \pi_i(1-\gamma y_i g_j(x_i))$ for $1\le i\le n$
  \State Divide all weights by their sum
\EndFor
\State \Return $x\mapsto\sgn\bigl(\sum_{j=1}^t g_j(x)\bigr)$
\end{algorithmic}
\end{algorithm}

The multiplicities in Algorithm~\ref{alg:vote} sum to $m$. The relative
frequency of each sample index differs from its weight by less than
$1/m$, so the total variation distance between the two laws is at
most $n/(2m)\le\gamma/2$. Conditional on all previous rounds, the
probability that none of the $K$ paths attains advantage $4\gamma$
on $S_j$ is at most
\[
 \exp\!\bigl(-K\exp(-C'(a+d/a))\bigr)\le\frac{\delta}{2t}.
\]
Otherwise the selected rule has advantage at least $\gamma$ under the
current weights. The algorithm checks this last condition exactly.
Over all $t$ rounds the probability of failure is at most $\delta/2$.

For each accepted rule $g_j$ the normalising factor is
$1-\gamma\sum_i \pi_i y_i g_j(x_i)\le1-2\gamma^2$. If the vote $g$
misclassifies $x_i$, at least half the voters err on that point.
The product of the multipliers for $x_i$ is then at least
$(1-\gamma^2)^{t/2}$. Comparing the total unnormalised weight of
the misclassified examples with that of the entire sample gives
\begin{equation}\label{eq:boost}
 \widehat{\err}(g)
 \le\left(\frac{1-2\gamma^2}{\sqrt{1-\gamma^2}}\right)^t
 \le e^{-t\gamma^2}\le\eps/2 .
\end{equation}
For the middle inequality use $1-2u\le(1-u)^{3/2}$ for
$0\le u\le1/2$.

One may keep unnormalised integer weights, initially one, and use the
integer multipliers $2^{Ca}-y_i g_j(x_i)$. The cumulative fractions
then require $O(ta+\log(2n))$ bits per numerator or denominator. For
the bit model it suffices to supply $\eps$ and $\delta$ rounded down
to powers of two within a factor of two. In the sample size and the
iteration counts we may round logarithms upwards to integer bounds
within a constant factor.

\subsection{Counting}
Let $\mathcal H$ be the class of all rules obtainable from a single
path. We allow arbitrary subspaces, isomorphisms $F$ and cap directions,
positive cap thresholds and arbitrary cut-offs in~\eqref{eq:scores}.
Let $\Pi_{\mathcal H}(N)$ be the largest number of labellings induced
by $\mathcal H$ on any $N$ points. We claim that,
for an absolute constant $C_1$,
\begin{equation}\label{eq:growth}
 \log\Pi_{\mathcal H}(N)\le C_1 V_0\log(2N),\qquad
 V_0=(J+3)(d+1)^2 .
\end{equation}

Membership in a subspace amounts to testing whether the sum of the
squares of its defining linear forms vanishes. For the purpose of
counting, extend each map $F$ linearly to the ambient space. Each cap
requires one linear and one quadratic comparison by
Section~\ref{sec:arithmetic}. Multiplication by $Q$ reduces a threshold
test on the quadratic score to a single quadratic comparison. For the
linear score the required comparisons are
\[
 \frac{l}{\sqrt Q}\ge c\quad\Longleftrightarrow\quad
 \begin{cases}
  l\ge0\ \text{and}\ l^2\ge c^2Q,& c\ge0,\\
  l\ge0\ \text{or}\ l^2\le c^2Q,& c<0.
 \end{cases}
\]
In each case the comparison is made only after membership in the
subspace has been established.

A polynomial comparison of degree at most two is a linear threshold
test on $O((d+1)^2)$ monomials. Two such tests suffice for equality.
The VC dimension bound for linear thresholds and Sauer's lemma
\cite{VC71,Sauer72} give at most $\exp(O((d+1)^2\log(2N)))$
labellings per test. A path uses $O(J+3)$ tests, combined by successive
intersections, a final prediction and the choice of a constant on the
complement. There are $2^{O(J+3)}$ possible arrangements of
these tests. This proves~\eqref{eq:growth}.

Let $\mathcal G_t$ consist of all unweighted votes of $t$ members
of $\mathcal H$. Since the labellings of the voters determine that
of the vote,
\[
 \log\Pi_{\mathcal G_t}(N)\le t\log\Pi_{\mathcal H}(N).
\]
In particular, the number $K$ of paths tried in a round does not
occur in this bound.

\subsection{Generalisation}
Write $\err(g)$ for the probability of error on a fresh example.
We give the estimate which accounts for the dependence on $\eps$ in
Theorem~\ref{thm:main}. For $n\eps$ greater than an
absolute constant,
\begin{equation}\label{eq:transfer}
 \Pr\!\left(\exists g\in\mathcal G_t:
    \widehat{\err}(g)\le\eps/2,\
    \err(g)>\eps\right)
 \le 2\Pi_{\mathcal G_t}(2n)\exp(-3n\eps/200).
\end{equation}
To prove this, draw an independent second sample of size $n$.
If the event in~\eqref{eq:transfer} occurs, choose a vote $g$
witnessing it on the first sample. By a binomial tail bound, with conditional probability
at least $1/2$ it makes at least $3n\eps/4$ errors on the second.
It suffices, therefore, to bound twice the probability that some
vote satisfies both empirical inequalities.

Pair corresponding observations in the two samples and interchange
the members of each pair independently with probability $1/2$. This
leaves the joint law unchanged. Conditional on the original pairs,
fix a pattern of predictions with $k$ errors in all. The two
inequalities require $k\ge3n\eps/4$ and at most $2k/5$ errors in the
first sample. After the interchanges the number of errors in the
first sample has mean $k/2$. It is a constant plus a sum of at most
$k$ independent fair bits, one for each pair with precisely one error.
The probability of a downward deviation of at least $k/10$ is at most
$\exp(-k/50)$ by the exponential bound for sums of fair bits.
Summing over the possible patterns gives~\eqref{eq:transfer}.

\Needspace{11\baselineskip}
\begin{proof}[Proof of Theorem~\ref{thm:main}]
Put $v=tV_0$ and take
\[
 n=\left\lceil\frac{C_2}{\eps}
       \left(v\log\frac{2v}{\eps}+\log\frac4\delta\right)\right\rceil
\]
for a sufficiently large absolute constant $C_2$. By~\eqref{eq:growth}
the right-hand side of~\eqref{eq:transfer} is at most $\delta/2$.
Indeed, using $\log(1+x)\le x$, we may bound $v\log(4n)$ by a constant
multiple of $v\log(2v/\eps)+\log(4/\delta)$ plus $O(v\log C_2)$.
Together with~\eqref{eq:boost} and the bound on the probability of
failure, this proves that $\err(g)\le\eps$ with probability at least
$1-\delta$.

Since $\log V_0=O(a)$ and $\gamma^{-1}=\exp(O(a))$, the number of
independent examples is at most
\[
 \frac{\exp(O(a))\log^2(2/\eps)+O(\log(2/\delta))}{\eps}.
\]
The same examples suffice for all $t$ rounds, with
$m,t\le\exp(O(a))\poly(1/\eps,\log(2/\delta))$. In each round we
try $K=\exp(O(a+d/a))\,O(\log(2t/\delta))$ paths. The bit cost of
a path is polynomial in $m,d,B$, giving the stated training time.

The classifier stores just the $t$ selected rules. To answer a query
we apply the successive subspace and cap tests of each rule. A point
which fails a test receives that rule's exterior label. For a point
passing all the tests we evaluate the local rule. We then take the
majority of the $t$ answers. The description length and the cost of
evaluation of each rule are polynomial in $m,d,B$. Hence both storage
and query time are bounded by $\exp(O(a))\poly(B,1/\eps,\log(2/\delta))$.
Substituting $a=\Theta(A)$ proves the theorem.
\end{proof}

%% file: main.bbl
\begin{thebibliography}{1}

\bibitem{APS26}
J.~Alman, S.~Patel, and R.~A. Servedio.
\newblock {\href{https://doi.org/10.1145/3798129.3800866}{Learning functions of
  halfspaces}}.
\newblock In {\em Proceedings of the 58th Annual ACM Symposium on Theory of
  Computing}, pages 1581--1591, 2026.
\newblock Full version,
  \href{https://arxiv.org/abs/2603.08700v2}{arXiv:2603.08700v2}.

\bibitem{DTK23}
I.~Diakonikolas, C.~Tzamos, and D.~M. Kane.
\newblock {\href{https://doi.org/10.1145/3564246.3585191}{A strongly polynomial
  algorithm for approximate Forster transforms and its application to halfspace
  learning}}.
\newblock In {\em Proceedings of the 55th Annual ACM Symposium on Theory of
  Computing}, pages 1741--1754, 2023.
\newblock Full version,
  \href{https://arxiv.org/abs/2212.03008v1}{arXiv:2212.03008v1}.

\bibitem{KS11}
S.~Khot and R.~Saket.
\newblock {\href{https://doi.org/10.1016/j.jcss.2010.06.010}{On the hardness of
  learning intersections of two halfspaces}}.
\newblock {\em Journal of Computer and System Sciences}, 77(1):129--141, 2011.

\bibitem{Sauer72}
N.~Sauer.
\newblock {\href{https://doi.org/10.1016/0097-3165(72)90019-2}{On the density
  of families of sets}}.
\newblock {\em Journal of Combinatorial Theory, Series A}, 13(1):145--147,
  1972.

\bibitem{Schapire90}
R.~E. Schapire.
\newblock {\href{https://doi.org/10.1007/BF00116037}{The strength of weak
  learnability}}.
\newblock {\em Machine Learning}, 5(2):197--227, 1990.

\bibitem{Sherstov13}
A.~A. Sherstov.
\newblock {\href{https://doi.org/10.1007/s00493-013-2759-7}{Optimal bounds for
  sign-representing the intersection of two halfspaces by polynomials}}.
\newblock {\em Combinatorica}, 33(1):73--96, 2013.

\bibitem{Valiant84}
L.~G. Valiant.
\newblock {\href{https://doi.org/10.1145/1968.1972}{A theory of the
  learnable}}.
\newblock {\em Communications of the ACM}, 27(11):1134--1142, 1984.

\bibitem{VC71}
V.~N. Vapnik and A.~{\relax Ya}. Chervonenkis.
\newblock {\href{https://doi.org/10.1137/1116025}{On the uniform convergence of
  relative frequencies of events to their probabilities}}.
\newblock {\em Theory of Probability and Its Applications}, 16(2):264--280,
  1971.

\end{thebibliography}
